\documentclass[USenglish]{article}	
\usepackage[utf8]{inputenc}				%(only for the pdftex engine)
\usepackage[big,online]{dgruyter}	%values: small,big | online,print,work
\usepackage{lmodern} 
\usepackage{microtype}
\usepackage{xcolor}
\usepackage{upgreek}
 \usepackage{float}

\usepackage[backend=bibtex,natbib=true,hyperref=true,style=chem-acs]{biblatex}

\theoremstyle{dgthm}

\theoremstyle{dgdef}

\begin{document}

%%%--------------------------------------------%%%
	\articletype{Research Article}
	\received{January  07, 2024}
	\revised{Month	xx, xxxx}
  \accepted{Month	xx, xxxx}
  \journalname{De~Gruyter~Journal}
  \journalyear{2024}
  \journalvolume{XX}
  \journalissue{X}
  \startpage{1}
  \aop
 % \DOI{10.1515/sample-YYYY-XXXX}
%%%--------------------------------------------%%%

\title{Phase Diagram of the two- Dimensional Random Site Coulomb glass Model}
%\runningtitle{Effect of nanowire curviness on the resistance of nanowire-based networks}
%\subtitle{Insert subtitle if needed}

\author[1]{Narendra Chhetri}
%\ use * to mark the author as the corresponding author
%\author[2]{Shruti Aggarwal}
\author*[2]{Vikas Malik} 
\runningauthor{~Chhetri et al.}
\affil[1]{\protect\raggedright 
Jaypee Institute of Information Technology, Department of Physics and Material Science \& Engineering, Uttar Pradesh, India, e-mail: chhetrinarendra98@gmail.com}
\affil[2]{\protect\raggedright 
 Jaypee Institute of Information Technology, Department of Physics and Material Science \& Engineering, Uttar Pradesh, India, e-mail: vikasm76@gmail.com}
	
%\communicated{...}
%\dedication{...}
	
\abstract{In this paper, we investigate the finite-temperature phase transition in a two dimensional random site Coulomb glass model at half-filling using Monte Carlo simulations at small disorders.  The disorder is introduced by displacing the sites from their lattice positions. The critical temperature for each disorder strength was determined using the crossing of the Binder cumulant. For both disorders considered, our results indicate the existence of a charge-ordered phase below a disorder-dependent critical temperature $T_c$. The probability distributions of the staggered magnetization exhibit a characteristic double-peak structure near the corresponding critical temperatures. The observed behavior supports a second-order transition between the fluid and charge-ordered phases for both the disorder considered. Finite-size scaling analysis is employed to estimate the critical exponents and examine their dependence on disorder. The critical exponents associated with the correlation length ($\nu$) and susceptibility ($\gamma$) were found to be independent of disorder and consistent with the corresponding values for the short-range Ising model.}


\maketitle

\section{Introduction} 
The system of localized electrons that interact through non-screened Coulomb interactions is termed as Coulomb Glass(CG) \supercite{shklovskii2013electronic, pollak_book}. The interplay of disorder and long range nature of Coulomb interactions leads to glassy nature at high disorders \supercite{  pollak1984non,grannan1994grannan,mueller2004glass}. This glassy nature has been seen in experiments \supercite{vaknin2000aging, orlyanchik2004stress,kozub2008memory} and numerical simulations \supercite{bhandari2021relaxation,kolton2005heterogeneous,kirkengen2009slow}. The CG model is used to effectively study the properties of doped semiconductors, granular materials \supercite{beloborodov2007granular}, ultra-thin films \supercite{ultrathinfilms}, etc . The Hamiltonian used to model the CG system is given by \supercite{davies1982electron} 

\begin{equation}
H=\sum_{i=1}^{N}\phi_i n_i+
\frac{1}{2}\sum_{i\neq j}
\frac{e^2}{\kappa|\mathbf{r}_i-\mathbf{r}_j|}
(n_i-K)(n_j-K).
\end{equation}
where, $N$ denotes the total number of lattice sites, $n_i$ is the occupation number at the site $i$, which takes the value 0 or 1, and $\phi_i$ represents the random on-site energy. The quantities $K$,$\kappa$, $e$ represent the filling factor, dielectric constant of the medium, and the filling factor, respectively, while $r_i$ and $r_j$ denote the position vectors of sites $i$ and $j$ respectively. The second term describes the electrons that interacts through long-range Coulomb interactions.  Using pseudo-spin variable we can write the Hamiltonian in equation 1 as 

\begin{equation}
H=\sum_{i=1}^{N}\phi_i
\left(S_i+\frac{1}{2}\right)
+\frac{1}{2}\sum_{i\neq j}
\frac{e^2}{\kappa|\mathbf r_i-\mathbf r_j|}
S_iS_j.
\end{equation}
where $n_i=S_i+1/2$ , where $S_i=+1/2$ $(n_i=1)$ and $-1/2$ $(n_i=0)$ represent the occupied and empty sites, respectively.

The CG model can be studied using the two models, namely the Random Site model (RSM)\supercite{overlin2004effect} and the Lattice Site model \supercite{bhandari2017critical}. In the Lattice Site model, the sites form a regular lattice, and the disorder is introduced at the lattice sites as a random energy $\phi_i$. However, in the RSM the sites are randomly placed and the interaction term becomes disordered.  In a recent study of relaxation dynamics in the RSM Coulomb glass model at high disorder, both onsite energy disorder and positional disorder were incorporated \supercite{VM2026}.
 In this paper, we investigate 2D RSM with zero onsite disorder $(\phi=0)$,  The modified  Hamiltonian by dropping the first term in equation 2 is given by 
   \begin{equation}
H= \frac{1}{2}\sum_{i\neq j}
\frac{e^2}{\kappa|\mathbf r_i-\mathbf r_j|}
S_iS_j.
\end{equation}
where disorder is present only in the interaction term.

In this paper, we want to establish a phase diagram for the two dimensional (2D) CG RSM analogous to the work on the 2D \supercite{ bhandari2019finite} and 3D \supercite{goethe2009phase} lattice site model. To establish the phase diagram, it is necessary first to find the critical disorder$(r_c)$ in $T=0$. This was done for the 2D lattice \supercite{bhandari2017critical} and the RSM CG model \supercite{chhetri2026orderingdimensionalrandomsitecoulomb} showing that the 2D CG system has antiferromagnetic ordering for disorders less than the critical disorder. Once the phase diagram was established for the 2D lattice CG model, coarsening dynamics studies were carried out at zero disorder and less than the critical disorder \supercite{bhandari2019logarithmic}. The growth law for zero disorder was similar to that of a short range Ising ferromagnet. The effects of quenched temperature on coarsening at zero disorder were also investigated and showed that, although the growth of domains slows, the growth law remains unchanged \supercite{sharma2026effect}. This result has also been seen for the long range Ising model \supercite{schonherr2025temperature}. Thus, it was concluded that the long range nature of Coulomb interactions do not play a relevant role in ordering kinetics.  

In our recent work for 2D RSM \supercite{chhetri2026orderingdimensionalrandomsitecoulomb}, at T=0,  the critical disorder was found to be $r_c=0.49$. In this paper, we have worked in the region $r<r_c$, where $r$ denotes the strength of disorder in positioning of the sites. We have focused on the finite temperature phase transition for the disorder ($r$) less than the critical disorder ($r_c)$. 

In the disorder-free limit, Coulomb glass (CG) can be described as an antiferromagnetic Ising system with long-range interactions. At half-filling, the energetically favored configuration consists of alternating occupied and unoccupied sites, forming a checkerboard pattern of charge ordering. This ordered phase can be characterized by the staggered magnetization per site (order parameter), which is defined as
  \begin{equation}
m_s=\frac{1}{N}\sum_{i=1}^{N}S_i(-1)^i,
\end{equation}
where \(N\) denotes the total number of lattice sites and \(S_i\) represents the spin variable associated with the site \(i\).

We first discuss the results for the lattice CG model. Parallel tempering \supercite{goethe2009phase} and population annealing \supercite{barzegar2019numerical} Monte Carlo simulation of the 3D lattice CG model revealed a phase diagram closely resembling that of the random field Ising model (RFIM) \supercite{wu2006numerical}. At zero temperature, a critical disorder threshold ($W_{c}$) separates a charge-ordered (CO) phase below \(W_{c}\) from a disordered phase above it. For disorders less than $W_{c}$, the three-dimensional CG lattice model undergoes a second-order phase transition from  the paramagnetic state to the CO state at a critical temperature \(T_{c}\) \supercite{goethe2009phase}. The system exhibits two fixed points at \((W = 0, T = T_c)\) and \((W = W_c, T = 0)\) that mirror the behavior of the RFIM. For \(W < W_c\), the critical exponents found in the studies of the CG model \supercite{goethe2009phase} agree with the fixed-point values $W=W_c, T=0$, just as observed in the RFIM\supercite{middleton2002three,fytas2013critical,fytas2013universality}. Thus, at low disorders, both models belong to the same universality class in three dimensions.

The random bond Ising model (RBIM) is a short range analog of the random site Coulomb glass model. The interplay between disorder and interactions produces distinct features in the phase diagrams of the two-dimensional RBIM, RFIM and Coulomb glass (CG). In 2D RBIM, randomly distributed exchange interactions introduce disorder, producing a temperature–disorder phase diagram split into ferromagnetic and paramagnetic phases by a critical boundary. Along the Nishimori line, the model also features a multicritical point that divides different regimes of critical behavior \supercite{cho1997criticality,merz2002two}. In contrast, RFIM introduces quenched randomness through local magnetic fields that compete with the ferromagnetic exchange interaction. In two dimensions, even arbitrarily weak random fields destroy long-range ferromagnetic order in the thermodynamic limit, preventing the survival of a ferromagnetically ordered phase at finite temperatures \supercite{imry1975random,aizenman1989rounding}. Temperature and disorder strength compete to shape the phase diagram of a lattice site 2D CG model yielding a charge-ordered phase at $T<T_C$ and $W<W_C$. In the low-disorder regime, Monte Carlo simulations indicate a disorder-dependent critical temperature and second-order transitions, with no signs of an intermediate spin-glass phase \supercite{bhandari2019finite}.

In three dimensions, the combined effects of disorder and interactions lead to richer phase diagrams for the RBIM. In RBIM, random exchange interactions produce three distinct phases: ferromagnetic, paramagnetic, and spin-glass. In the temperature–disorder plane, the phase boundaries separating them intersect at a multi-critical point called the Nishimori point \supercite{reger1986three,hasenbusch2007magnetic}. %Unlike the two-dimensional case, the three-dimensional RBIM exhibits a spin-glass phase at finite temperature. The 3D RFIM phase diagram comprises the ferromagnetic and paramagnetic regions divided by a critical line in the temperature–disorder plane. Low temperatures and weak random fields allow ferromagnetic order to survive, whereas increasing either temperature or disorder destroys long-range order and favors the paramagnetic phase. At zero temperature, the phase boundary terminates at a critical disorder value, and a zero temperature fixed point controls its critical behavior \supercite{bricmont1988phase,wu2005ground} . In contrast to RBIM, the conventional RFIM lacks an equilibrium spin-glass phase \supercite{migliorini1998global}. The three-dimensional Coulomb glass, on the other hand, exhibits a CO phase at low disorder, which disappears with increasing temperature or disorder. Conversely, the 3D Coulomb glass features a charge-ordered phase at low disorder that disappears upon raising the temperature or disorder. In three dimensions, the existence of a glass transition in the CG model for disorder \(W > W_c\) with \(W_{c}\) denoting the critical disorder—is still debated. Population annealing simulations indicate that the system undergoes a glass transition as the temperature is lowered\supercite{barzegar2019numerical},while equilibrium studies using exchange Monte Carlo observe no glass transition upon cooling \supercite{goethe2009phase}.

The paper is organized as follows. In section 2, we
look at the simulation details. The results are shown in section 3 . In section 4, we discuss our results and give conclusions.

\section{Simulation details}

The sites are first arranged on an \(L \times L\) square lattice. To introduce disorder of strength \(r\) each site is shifted from its original lattice position by a random distance \(d\) sampled from the probability distribution.
 \begin{equation}
        P(d)= \begin{cases}
            \dfrac{1}{r}, &  0< d \leq r\\
             
              0, & d>r
        \end{cases}
        \end{equation}
The angle of displacement is chosen uniformly from 0 to $2\pi$. Consequently, each site can be moved to any point within a circle of radius \(r\) centered on its original lattice site.

To investigate the equilibrium properties of the random site CG model, we performed Monte Carlo (MC) \supercite{binder2022monte,newman1999monte} simulations on a charge-neutral, half-filled square lattice of $N = L \times L$ sites. Starting from a completely random spin configuration, the system was annealed down to $T=0.01$ using the Metropolis algorithm \supercite{metropolis1953equation} with Kawasaki dynamics. One use Kawasaki dynamics, since the total number of electrons are conserved. To compute the change in system energy $\Delta E$, when an electron jumps from site $i$ $(S_i=+1/2)$ to an empty site $j$ $(S_i=-1/2)$ we use,
\begin{equation}
 \Delta E= \epsilon_j - \epsilon_i - \frac{1}{r_{ij}} 
      \end{equation} 
      where $\epsilon_j$, $\epsilon_i$ are the Hartree energies of the hole and electron at the site j, i respectively.  The  Hartree energy $\epsilon_i$ \supercite{mott1984electronic,efros1975coulomb} is defined as the energy cost of removing (adding) an electron from an occupied site (empty site) i, while keeping all other site occupancies fixed. The Hartree energy of a particle at site k is defined as 
      \begin{equation}
          \epsilon_k = \sum_{l\neq k} J_{kl} S_l
               \end{equation}
Following each accepted move, the Hartree energy is updated across all sites. This sequence defines a single MC step, with N MC steps (where N = L² is the total number of sites) constitutes a  MC sweep. At each temperature, \(n_{r}\) MC sweeps were performed to reach equilibrium. The temperature was lowered in small increments, with MC simulations run beyond the equilibration time  \(n_{r}\) at each temperature. All thermodynamic quantities were calculated using time average of data for times greater than the equilibration time for each disorder configuration. 

We have taken five system sizes L= 16, 20, 24, 32, 40. The number of disorder configurations taken for system sizes 16, 20, 24, 32, 40 are 1000, 1000, 600, 500, and 400 respectively. The study was done for the disorder values 0.20 and 0.30.

\section{Results and Discussions}

\subsection{Binder cumulant (g)}

\begin{figure}[H]
    \centering
    \begin{minipage}{0.49\textwidth}
        \centering
        \includegraphics[width=\linewidth]{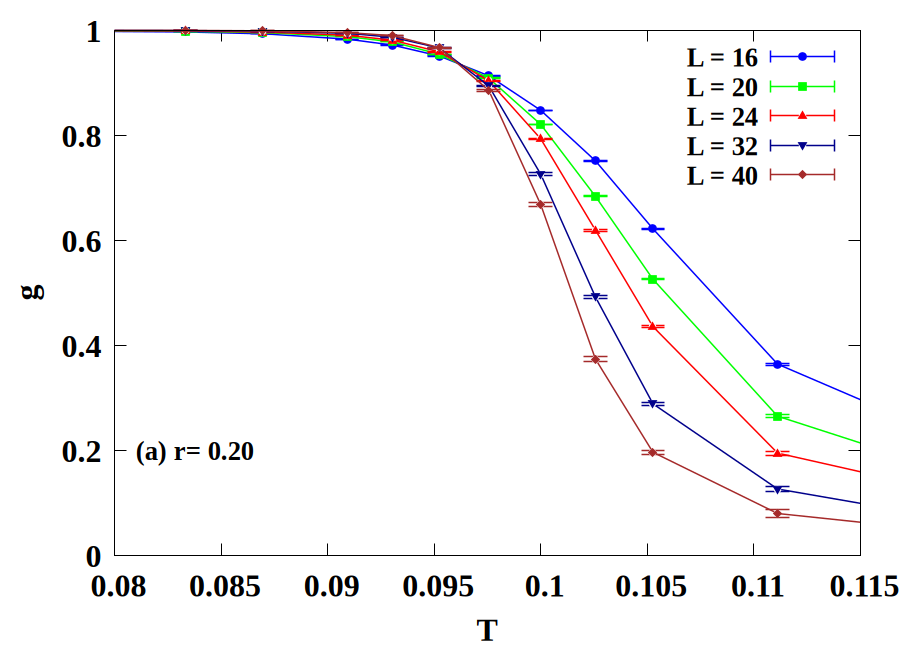}
    \end{minipage}
    \hfill
    \begin{minipage}{0.49\textwidth}
        \centering
        \includegraphics[width=\linewidth]{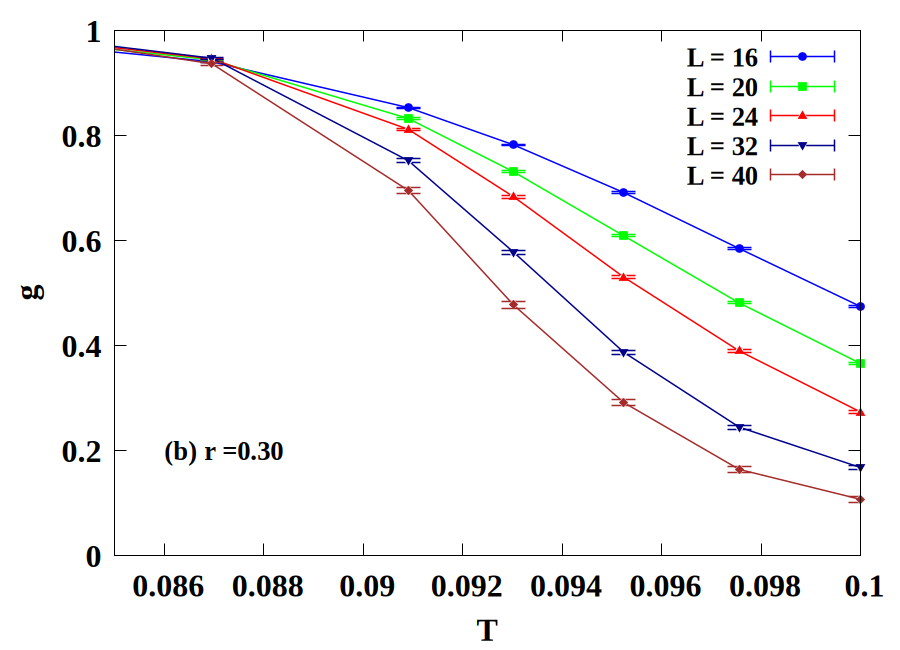}
    \end{minipage}
    \caption{Binder cumulant (g) vs temperature ($T$) at (a) $r=0.20$ and (b) $r=0.30$. The crossing of this data for different system sizes gives us a value of the critical temperature, $T_c= 0.0961$ for $r=0.20$ (a) and 0.0875 for $r=0.30$ (b).}
    \label{g_vs_T}
\end{figure}

The critical temperature for each disorder strength was obtained from the Binder cumulant, which reliably identifies phase transitions in finite-size simulations. It is defined as \supercite{binder1981critical}
\begin{equation}
g(T) = \frac{1}{2} \Bigg( 3 - \frac{[\langle m^4 \rangle]}{[\langle m^2 \rangle^2]} \Bigg),
\end{equation}
where (m) is the order parameter, (L) is the linear system size, and $(\langle m^2\rangle)$ and $(\langle m^4\rangle)$ denote the second and fourth moments of the order parameter, respectively, [...] denotes the disorder average and $<...>$ denotes the time average. Below the critical temperature $T < T_c$, in the charge-ordered phase, \(g\) approaches \(1\)  whereas above \(T_{c}\) in the paramagnetic phase, it drops toward \(0\). The staggered magnetization per site defined in equation 4 is the order parameter of our system. To estimate the critical temperature, the Binder cumulant was plotted as a function of temperature for different system sizes. Near the critical point, the cumulant curves for different system sizes intersect at a common temperature. This intersection provides an estimate of the critical temperature, (\(T_c)\), for the corresponding disorder strength. Figure \ref{g_vs_T} shows the plot between the Binder cumulant (g) and the temperature ($T$) at (a) $r=0.20$, and (b) $0.30$.  The crossing of Binder cumulant data for different system sizes gives us a value of the critical temperature, $Tc= 0.0961$ for $r=0.20$  (Figure~1a) and $T_c = 0.0875$ for $r=0.30$ (Figure~1b). Thus,  the critical temperature decreases as the strength of the disorder increases. Similar results were obtained for lattice CG model in two and three dimensions \supercite{bhandari2019finite,bhandari2020charge}

From the intersection of graphs for different L, we find the value of the critical temperature for the corresponding disorder. The value of critical temperature $T_c$ for disorders  0.20, 0.30 is 0.0961 and 0.0875, respectively. 

\subsection{Staggered magnetization}

\begin{figure}[H]
    \centering
    \begin{minipage}{0.48\textwidth}
        \centering
        \includegraphics[width=\linewidth]{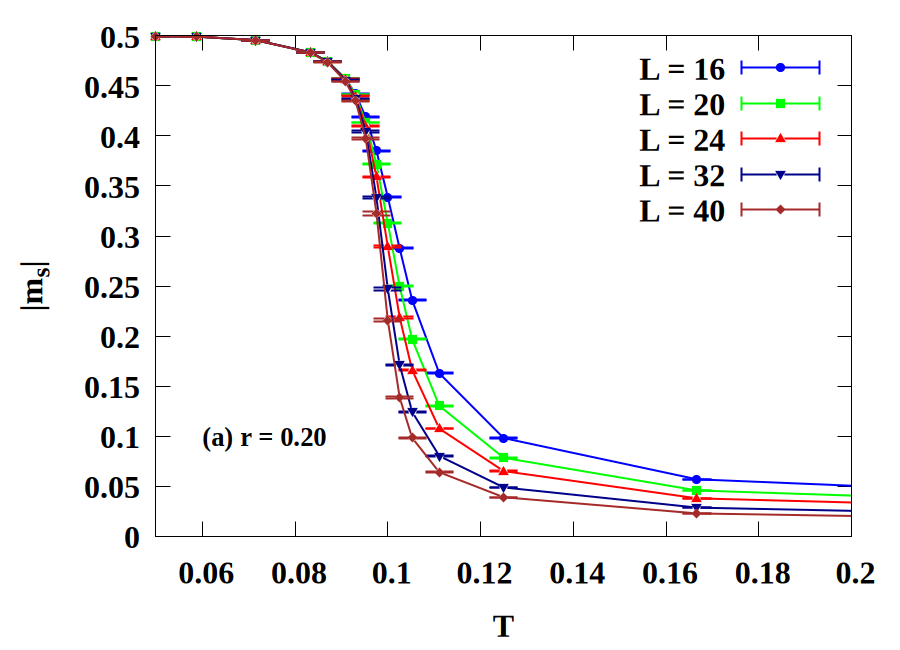}
    \end{minipage}
    \hfill
    \begin{minipage}{0.48\textwidth}
        \centering
        \includegraphics[width=\linewidth]{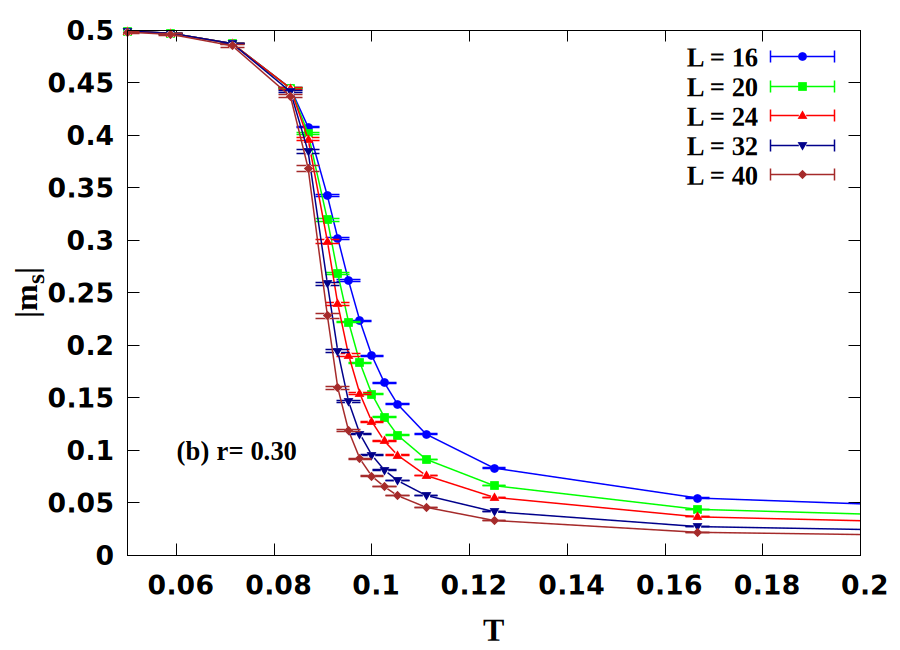}
    \end{minipage}
    \caption{(a), (b) Behavior of absolute value of the staggered magnetization $|m_s|$ as a function of temperature (T) for different system sizes at each disorder.}
    \label{ms_vs_T}
\end{figure}

Since we have antiferromagnetic ordering at zero disorder, the staggered magnetization serves as an order parameter for identifying the ordered phase and is particularly useful for studying the transition from the charge-ordered state to the disordered state. The ground state have two fold degeneracy with $m_s=0.5$ and $m_s=-0.5$. The temperature dependence of the absolute value of the staggered magnetization for different disorder strengths is shown in Figure~\ref{ms_vs_T}a and b, corresponding to $r=0.20$ and $r=0.30$, respectively. In the low-temperature regime, the finite staggered magnetization reflects long-range charge order. Upon increasing the temperature, thermal fluctuations weaken this order, steadily reducing the staggered magnetization. The order parameter falls steeply near the transition temperature and vanishes toward zero at high temperatures, signaling the disordered phase.

\subsection{Susceptibility}
\begin{figure}[H]
    \centering
    \begin{minipage}{0.49\textwidth}
        \centering
        \includegraphics[width=\linewidth]{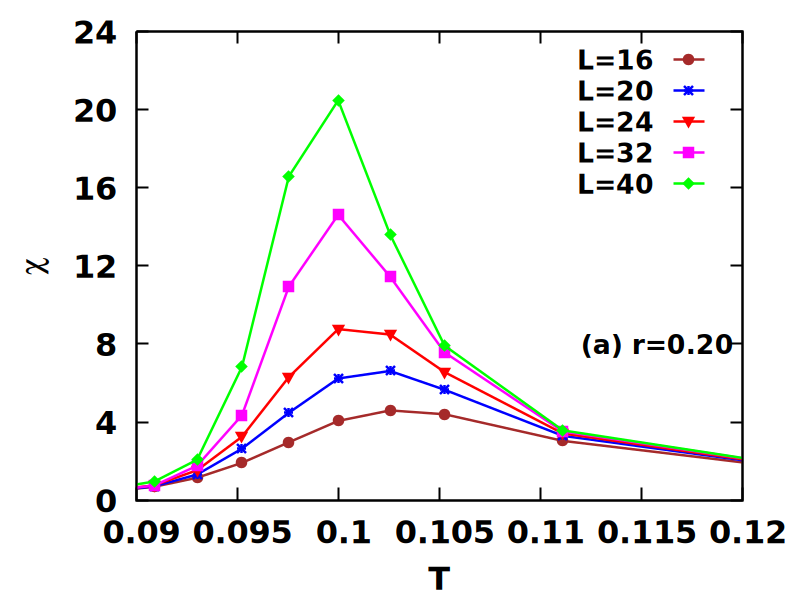}
    \end{minipage}
    \hfill
    \begin{minipage}{0.49\textwidth}
        \centering
        \includegraphics[width=\linewidth]{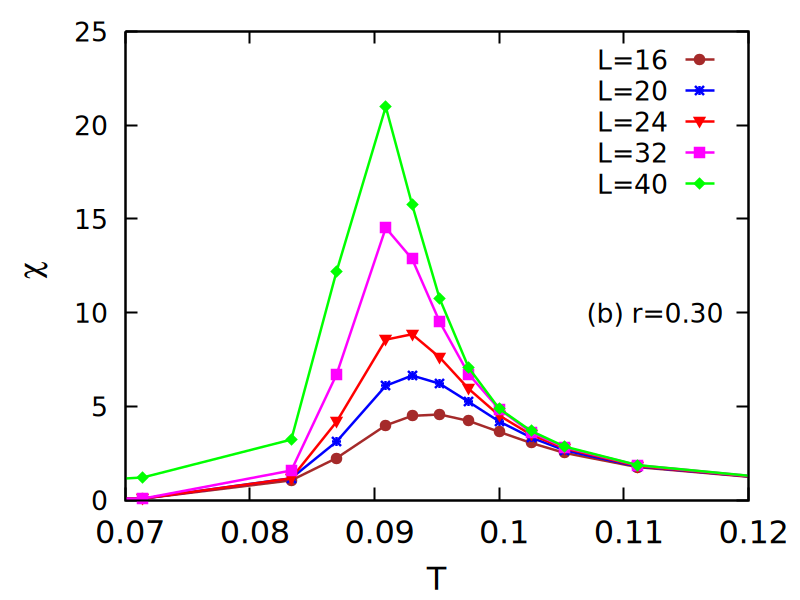}
    \end{minipage}
    \caption{Temperature dependence of the  susceptibility, $\chi$
for all $L$ at different disorders at  (a) $r=0.20$ and (b) $r=0.30$}
    \label{xi_vs temp}
\end{figure}

The  susceptibility $(\chi)$ was also examined for different disorder strengths to study the response of the system to thermal fluctuations near the phase transition. The susceptibility is calculated using the following equation \supercite{mobius2009critical}
\begin{equation}
 \chi=N\left[\langle m_s^2\rangle-\langle m_s\rangle^2\right]  
\end{equation}
 [...] denotes the disorder average and $<...>$ denotes the time average. Figure~\ref{xi_vs temp} shows the variation of susceptibility with temperature for different system sizes at disorder strengths $r=0.20$ and $r=0.30$, corresponding to Figure~3a and b, respectively.

 As the temperature approaches the critical temperature, the susceptibility increases due to fluctuations in the staggered magnetization. Increasing the system size $L$ sharpens the peak of $\chi$ around $T_c$ for both disorders. 

\subsection{Finite-size scaling and critical exponents}
To investigate the critical behavior of the system near the phase transition, finite-size scaling (FSS) analysis was performed for different disorder strengths.  Finite-size scaling provides a way to analyze the behavior of the system near the critical point and extract the corresponding critical exponents.

After determining the critical temperature $T_C$ from the intersection of the Binder cumulant curves for different system sizes, a further scaling analysis was performed to estimate the critical exponent $\nu$. For this purpose, the Binder cumulant was rescaled according to \supercite{bhatt1988numerical} 
\begin{equation}
    g(T)= \Tilde{g}[L^\frac{1}{\nu}(T-T_C)],
\end{equation}
where  $\nu$ is the critical exponent of the correlation-length. 

The value of the critical exponent $\nu$ found  for the disorder 0.20 and 0.30 are 1.03 and 1.07, respectively. For these values of $\nu$, the best data collapse was obtained \supercite{melchert2009autoscale}.

To determine the order-parameter critical exponent $\beta$ , we performed a finite-size scaling analysis of the staggered magnetization. The scaling relation for the staggered magnetization is \supercite{PhysRevB.52.6659}
\begin{equation}
    m_s(T,L)=L^{-\beta/\nu}
\Tilde{m}  \left[(T-T_c)L^{1/\nu}\right],
\end{equation}
where $\beta$ is the critical exponent of the order-parameter. Using $T_c$ and $\nu$ extracted from the crossing of the Binder cumulant and  auto-scaling of the Binder cumulant, respectively, the scaling was performed to extract the value of $\beta$.  The values of $\beta$ obtained are tabulated in Table 1. The  value of $\beta$  found for the 0.20 and 0.30 disorder is different from the zero disorder case. The finite but very small value of $\beta$ does not allow us to  determine the order of the transition.

\begin{figure}[H]
    \centering
    \begin{minipage}{0.49\textwidth}
        \centering
        \includegraphics[width=\linewidth]{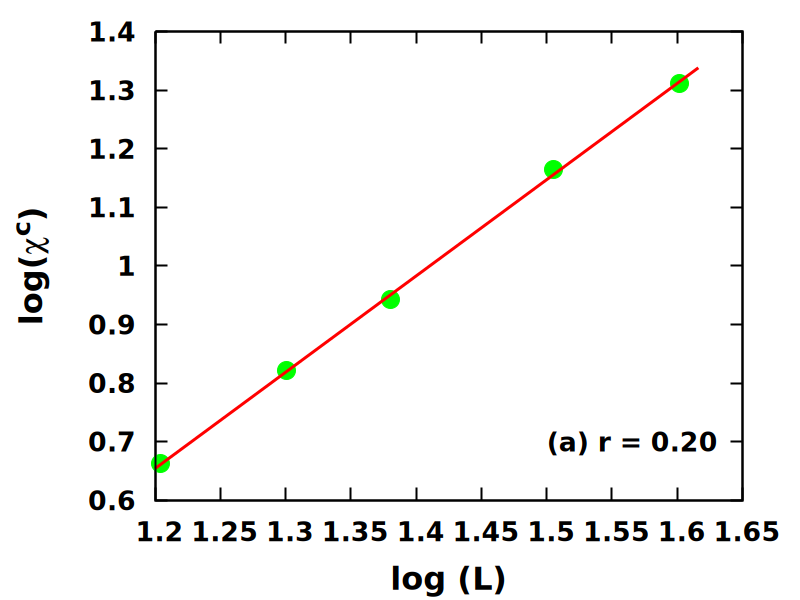}
    \end{minipage}
    \hfill
    \begin{minipage}{0.49\textwidth}
        \centering
        \includegraphics[width=\linewidth]{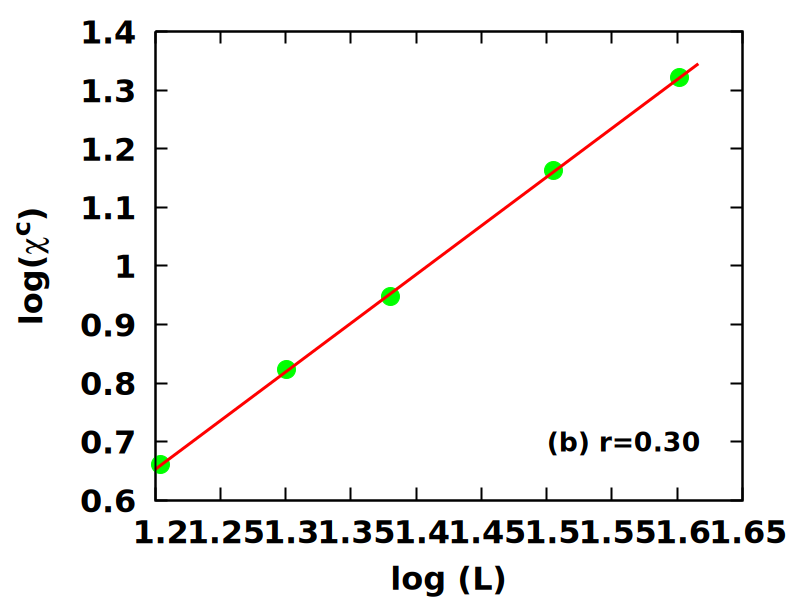}
    \end{minipage}
    \caption{(a), (b) A  log $(L)$ versus log($\chi^c$) plot of the peak value of susceptibility as a function of $L$. The data is fitted into a straight line. The slope of the straight line gives the value of $\frac{\gamma}{\nu}$ for each disorder case.}
    \label{log_chi_vslog_L}
\end{figure}

Similarly, susceptibility can also be analyzed using the following scaling relation \supercite{PhysRevB.52.6659}
\begin{equation}
    \chi(T,L)= L^\frac{\gamma}{\nu}\Tilde{\chi}[(T-T_c)L^\frac{1}{\nu}]
\end{equation}
 where $\gamma$ is the critical exponent of susceptibility. At $T=T_c$ equation 12 can be written as
 \begin{equation}
     \chi^c\approx L^\frac{\gamma}{\nu}
      \end{equation}
where $\chi^c = \chi$ at $T=T_c$ denotes the maximum value of the susceptibility. The critical exponent ratio $\gamma/\nu$ is determined from the slope of the linear fit to the plot of $\log(\chi^c)$ versus $\log(L)$, as shown in Figure~\ref{log_chi_vslog_L}a and b, corresponding to $r=0.20$ and $r=0.30$, respectively.
The value of the critical exponent $\frac{\gamma}{\nu}$ for disorder 0.20 and 0.30 are $1.60 \pm 0.027$ and $ 1.66 \pm 0.011$ respectively. To summarize, we have made a table showing the critical exponents at the different values of the disorders in table \ref{tab:exponents}.

\begin{table}[htbp]
\centering
\refstepcounter{table}
\label{tab:exponents}
\begin{tabular}{ccccc}
\hline
$r$ & $T_c$ & $\nu$ & $\beta$ & $\gamma/\nu$ \\
\hline
0.20 & 0.0961 & 1.03 & 0.014 & 1.60 $\pm $ 0.027  \\
0.30 & 0.0875 & 1.07 & 0.023 & 1.66 $\pm$ 0.011 \\
\hline
\end{tabular}

\caption{Critical parameters for different disorder strengths.}
\label{tab:critical}
\end{table}

The values of the critical exponents for the 2D CG lattice model at zero disorder case are $ \frac{\gamma}{\nu}=1.690 \pm 0.0772$, $\beta=0.1228$ and $ \nu = 1.024$ \supercite{bhandari2019finite}. The critical exponent values for the 2D Ising model are $ \frac{\gamma}{\nu}=1.75$, $\beta=0.125$ and $ \nu = 1.0$. It was shown that the critical exponents for 2D (3D) CG model at zero disorder are similar to the 2D(3D) Ising model \supercite{mobius2009critical}. This implies that the lattice CG model at zero disorder is in the same universality class as the short range Ising model \supercite{mobius2009critical}. For the 2D CG RSM model, the critical exponent $\beta$ differs from that of the zero-disorder 2D CG model, whereas the other critical exponents, $\nu$ and $\gamma/\nu$, remain similar. This behavior contrasts with that of the 2D RBIM, where the critical exponents at weak disorder are governed by the zero-disorder, finite-temperature fixed point.

\begin{figure}[H]
    \centering
    \includegraphics[width=1\linewidth]{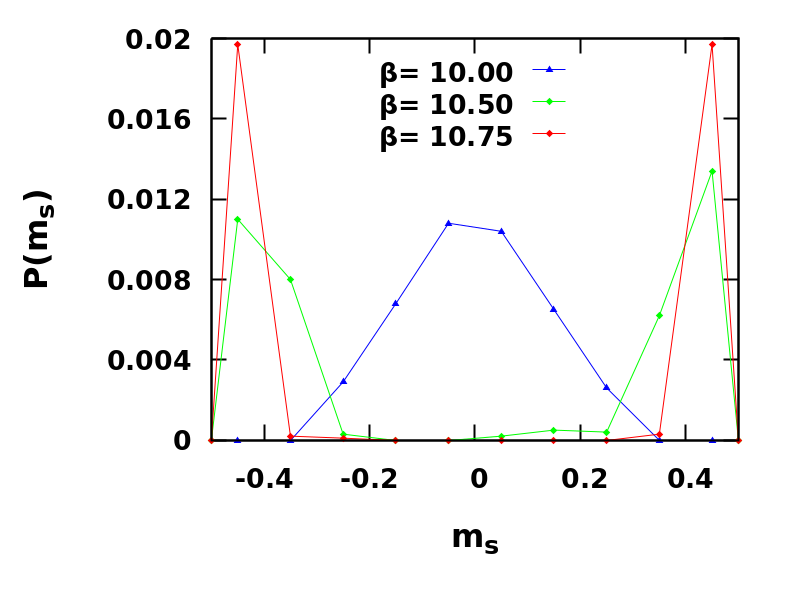}
    \caption{The distribution of $P(m_s)$ for $L=48$, $r=0.20$ around $T_c$ ($\beta_c= 10.40$) at $\beta= 10.00, 10.25, 10.75$. No sign of coexisting phase found.}
    \label{P(ms)}
\end{figure}

\section{Probability distribution of the staggered magnetization}
To gain further insight into the order of the phase transition, we examine the probability distribution of the staggered magnetization $(P(m_s))$, for different temperatures at a fixed disorder strength. In a first-order phase transition, plotting \(P(m_s)\) from \(-m_{s}\) to \(+m_{s}\) typically produces three-peak structure, with sharp peaks centered near $m_s = 0.5, -0.5$ and $0$. The evolution of this distribution with temperature therefore offers a useful way to investigate the order of the transition from the disordered fluid phase to the charge-ordered phase. 

The figure \ref{P(ms)} shows the plot between $P(m_s)$ and $m_s$ for the system size $L=40$ and the disorder value 0.20. As can be seen, no three-peak structure emerges near the critical temperature, suggesting the absence of a first-order transition between the charge-ordered (CO) and disordered phases. Similarly, no three peak structure was found for the lower $L$ values and for the disorder value 0.30. Figure \ref{P(ms)} shows a two peak structure with peaks at $m_s= 0.5, -0.5$ for $T<T_c$ ($\beta= 10.50, 10.75 $) and single peak around $m_s$ = 0.0 for $T>T_c$ ($\beta= 10.00) $.

\section{Conclusions}

In this paper, we have investigated the two-dimensional RSM CG model at finite temperatures and weak disorder strengths using Monte Carlo simulations. Here, we present evidence for a finite-temperature, second-order phase transition from the paramagnetic phase to the COP at disorders less than the critical disorder as the system temperature is decreased. The small values of $\beta$ and non-appearance of the three peak structure plus the continuity seen in the plot of the staggered magnetization around the critical temperature gave us  strong reason to believe that the transition from the COP to the disordered phase is of the second order. We found that our critical temperature decreases with the increasing disorder, whereas the values of the critical exponents in different disorder cases were almost the same. 
The value of the finite disorder exponent is different from the zero disorder case. In the 2D short range RBIM model, the critical exponents at small disorders are consistent with the zero disorder case. So 2D RSM CG model and 2D RBIM model are not in the same universality class.

The present work opens up the possibility of investigating coarsening dynamics in the two-dimensional RSM CG model. A more realistic description of a Coulomb glass system should incorporate both onsite energy disorder and positional disorder. It would therefore be interesting to investigate the phase diagram of such a model to gain further insight into the behavior of realistic Coulomb glass systems.

\begin{acknowledgement}
 V.M. acknowledges funding from the Science and Engineering Research Board, India, under Research Grant No. CRG/2022/004029. We wish to thank the high-performance computing facility 'Ramanujam Universe' at JIIT Noida for the computational facility.

%\funding{Sample text inserted for demonstration.}
% This section is a list of funder names and grant numbers

\end{acknowledgement}

%\bibliography{...}

\printbibliography

\end{document}